\documentclass[12pt]{revtex4}
\usepackage{amsmath,amssymb,bm}
\usepackage{graphicx}
\usepackage{hyperref,xcolor}

\DeclareGraphicsExtensions{.pdf,.png,.jpg,.eps}

\begin{document}

\title{Parameterized quantum annealing strategy for many-body neural network quantum states}
\author{Cunyuan Jiang}
\email{cunyuanjiang@zzu.edu.cn}
\author{Peng Xu}
\author{Shilei Su}
\email{slsu@zzu.edu.cn}
\affiliation{School of Physics, Zhengzhou University, Zhengzhou 450001, Henan, China}

\begin{abstract}
    Neural-network representations have demonstrated remarkable expressive power for many-body quantum states whose Hilbert-space dimension grows exponentially with the system size. Efficient optimization of the network parameters therefore remains an important issue for applications of this method. In this work, we show that a neural-network representation of the ground state of a one-dimensional transverse-field Ising model in the weak-field regime can be optimized from random initialization by applying a parameterized quantum annealing strategy, in which the strength of the quantum-fluctuation term is decreased between successive rounds of optimization. For the model with \(N=100\) spins, this strategy reduces the relative energy error at \(h=0.1\) by approximately three orders of magnitude compared with direct optimization using the same network architecture. These results suggest that parameterized quantum annealing can serve as a useful strategy for improving the optimization of neural network quantum states.
\end{abstract}

\maketitle

\section{Introduction}
The quantum many-body problem remains challenging because the dimensionality of the Hilbert space grows exponentially with the number of quantum particles. Since the seminal work by Carleo et al.\cite{neuralnetwork} in 2017, neural networks have become powerful tools for representing the ground states of quantum many-body Hamiltonians owing to their exponential expressibility with respect to the number of network parameters.\cite{Gu2026,Lange_2024,PhysRevB.97.035116,PhysRevLett.121.167204,PhysRevB.107.195115,PhysRevLett.125.100503,PhysRevLett.131.046501,doi:10.1126/sciadv.abl6850} Although the expressibility of neural networks is widely recognized for such problems,\cite{PhysRevB.97.035116} their optimization, like other optimization problems that seek the global minimum in a complex landscape, still lacks effective strategies.

Current popular strategies for optimizing neural network representations of quantum many-body states focus on two aspects. The first concerns algorithms for updating the network parameter set, such as gradient descent, stochastic reconfiguration,\cite{neuralnetwork} which uses the quantum geometric tensor to adjust the update direction, and the moment-adaptive reconfiguration heuristic,\cite{Gu2026} which combines several preceding update algorithms. These parameter-update algorithms improve the efficiency of convergence toward a minimum but do not, by themselves, resolve the difficulty of finding the global minimum when the energy landscape of the network parameters is extremely rugged. The smoothness of the landscape is sensitive to the parameters of the Hamiltonian. For example, when the transverse field describing spin-flip quantum fluctuations is weak, magnetic order tends to emerge, and the wavefunction coefficients are highly concentrated on a small number of configurations.\cite{Stinchcombe_1973,PhysRevB.110.075112,PhysRevB.103.245135} In contrast, strong quantum fluctuations lead to approximately uniformly distributed ground-state wavefunction coefficients, which are closer to a randomly initialized neural network representation. Without the preparatory assumption that the ground state of the weak transverse-field Ising model should be close to a classical (anti-)ferromagnetic order, it is difficult to train the neural network from a completely random initial parameter set. The same issue arises in the half-filled Hubbard model in the Mott-insulating, strongly correlated regime, where the onsite energy due to the Coulomb interaction between two electrons is much larger than the hopping term.\cite{Mott_1937,Mott_1949,RevModPhys.40.677} In this case, antiferromagnetic order emerges and quantum hopping of electrons is suppressed.\cite{PhysRev.115.2,PhysRevX.5.041041,PhysRevLett.62.591}

The second aspect, as suggested above, is to introduce a suitable preparatory assumption about the ground state through pretraining or a pinning field, thereby guiding the optimization toward the correct ground state.\cite{Gu2026} Such a preparatory assumption relies on knowledge of the specific physical problem and therefore limits the generality of the neural network quantum state method. Consider, for example, replacing the classical part of the transverse-field Ising model with a spin-glass model,\cite{Sherrington2025,Parisispinglass} in which the interactions between spins are random. The ground state of such a model cannot be assumed in a simple form. Similarly, the antiferromagnetic Ising model on a frustrated lattice faces the same difficulty due to the lack of preparatory knowledge about its ground state.\cite{PhysRev.79.357,PhysRevB.7.5017}

These considerations highlight the value of general optimization strategies that approach the ground state from random network parameter initialization without a preparatory assumption. Inspired by Ref.~\cite{scienceannealing,leone2026solvingclassicalquantumspin,condmat7020038,SciPostPhys.18.3.112}, the concept of quantum annealing provides a natural route from an easy-to-capture ground state to a hard-to-capture ground state through a time-dependent Hamiltonian,\cite{scienceannealing,10.1098/rsta.2021.0417,Quinton2025}
\begin{equation}
    H(t) = \alpha (t) H_{\text{hard}} + \beta (t) H_{\text{easy}}, \label{annealingeq}
\end{equation}
where \(\alpha(t)\) and \(\beta(t)\) increase and decrease relatively slowly, respectively, as time progresses. For the transverse-field Ising model, the classical Ising part corresponds to the hard-to-capture term because its classical ground state contains only two spin configurations among an exponentially large number of configurations, whereas the transverse-field part corresponds to the easy-to-capture term because strong quantum fluctuations tend to produce a random configuration. In the Hubbard model, the hopping term describes a lattice free-electron gas and therefore constitutes the easy term,\cite{PhysRev.94.1498} while the Coulomb interaction is the hard term because it induces many-body correlations. The quantum annealing strategy provides a smooth and continuous deformation from the easy-to-capture ground state to the hard-to-capture ground state as the relative weights of the two parts of the Hamiltonian are changed.

In this work, we implement the parameterized quantum annealing strategy by decreasing the relative intensity of the transverse field step by step to optimize the neural network representation of the one-dimensional weak transverse-field Ising model with \(N = 100\) spins. Using the parameterized quantum annealing strategy without any preparatory assumption, the final optimized energy of a completely randomly initialized neural network ground state reaches high precision of \(0.99998\) relative to the exact ground-state energy. Direct optimization without transverse-field annealing cannot achieve this accuracy. Our work suggest high efficiency of the parameterized quantum annealing strategy on the optimization of neural network quantum state, especially when the Hamiltonian lies at the boundary of quantum to classical domination.

\section{Neural Quantum State Optimization with the Parameterized Quantum Annealing Strategy}

\begin{figure}
    \centering
    \includegraphics[width=0.5\linewidth]{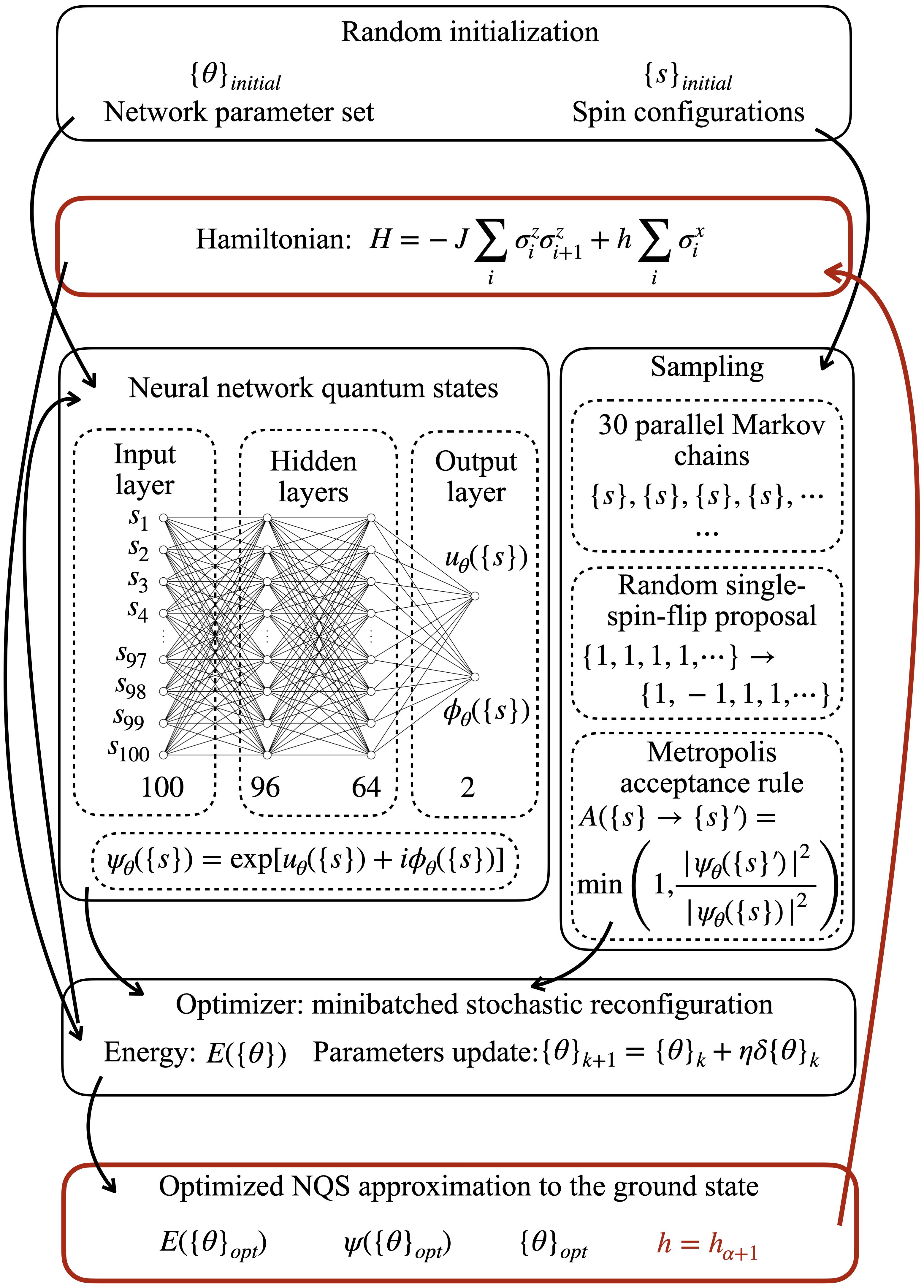}
    \caption{Schematic illustration of the neural quantum state optimization workflow and the parameterized quantum annealing strategy. The wavefunction $\psi_{\{\theta\}}(\{s\})$ is represented by a fully connected neural network with two outputs corresponding to the logarithmic amplitude and the phase. At each fixed transverse field $h_\alpha$, Born-distributed configurations are generated using $30$ parallel Markov chains with random single-spin-flip proposals and Metropolis acceptance. The sampled configurations are used to estimate the variational energy and update the network parameter set $\{\theta\}$ through minibatched stochastic reconfiguration. Only the first stage employs randomly initialized network parameters and spin configurations. After each optimization stage, the red outer loop advances the transverse field from $h_\alpha$ to $h_{\alpha+1}$ and initializes the next stage using the previously optimized parameter set $\{\theta\}_{\mathrm{opt}}$ and thermalized chain configurations. The final output is the optimized NQS approximation to the ground state, characterized by $E(\{\theta\}_{\mathrm{opt}})$ and $\psi_{\{\theta\}_{\mathrm{opt}}}$.}
    \label{figstrategy}
\end{figure}

Optimizing a neural-network representation of the ground state of a quantum many-body system typically involves four essential components, as illustrated by the black elements in Fig.~\ref{figstrategy}: a target Hamiltonian, a neural-network wavefunction ansatz, a sampling algorithm for Monte Carlo estimation, and a variational optimizer for updating the network parameters. Together, these components form a closed optimization loop in which the wavefunction generates Born-distributed samples, the samples determine the energy and its gradient, and the optimizer uses this information to improve the wavefunction. We describe these components of our implementation before introducing the additional outer loop required by the parameterized quantum annealing strategy.

The target Hamiltonian defines both the physical system and the variational objective. We consider the one-dimensional periodic transverse-field Ising model,
\begin{equation}
    H(h)
    =
    -J\sum_{i=1}^{N}\sigma_i^z\sigma_{i+1}^z
    -h\sum_{i=1}^{N}\sigma_i^x ,
    \qquad \sigma_{N+1}^z=\sigma_1^z ,
\end{equation}
where $N=100$, $J=1$, and $h$ is the transverse field. This model is exactly solvable, allowing the variational energies to be benchmarked against exact ground-state results.\cite{LIEB1961407,PFEUTY197079} For a given neural network parameter set $\{\theta\}$, the quantity to be minimized is
\begin{equation}
    E(\{\theta\};h)
    =
    \frac{\langle\psi_{\{\theta\}}|\hat H(h)|\psi_{\{\theta\}}\rangle}
    {\langle\psi_{\{\theta\}}|\psi_{\{\theta\}}\rangle}
    \geq E_0(h),
\end{equation}
where $E_0(h)$ is the exact ground-state energy at the corresponding transverse field.

The neural-network block in Fig.~\ref{figstrategy} provides the variational representation of the quantum state. We use a fully connected feedforward network with layer dimensions $100\rightarrow96\rightarrow64\rightarrow2$ and $\tanh$ activation functions, giving $16034$ real variational parameters. For each spin configuration $\{s\}$, the two outputs define the logarithmic amplitude and phase of the wavefunction,
\begin{equation}
    \psi_{\{\theta\}}(\{s\})
    =
    \exp\!\left[
    u_{\{\theta\}}(\{s\})
    +\mathrm{i}\phi_{\{\theta\}}(\{s\})
    \right].
\end{equation}
Global spin-flip symmetry is imposed exactly through the gauge fixing $\{s\}\mapsto s_1\{s\}$, which ensures $\psi_{\{\theta\}}(\{s\})=\psi_{\{\theta\}}(-\{s\})$. The network is initialized without physical priors: the weights are drawn from zero-mean Gaussian distributions with standard deviation $0.2/\sqrt{n_{\mathrm{in}}}$, and the biases have standard deviation $0.2$.

The sampling block in Fig.~\ref{figstrategy} enables Monte Carlo estimation without summing over the full Hilbert space. We use $30$ parallel Markov chains to sample the Born distribution
\begin{equation}
    p_{\{\theta\}}(\{s\})
    \propto
    |\psi_{\{\theta\}}(\{s\})|^2 .
\end{equation}
Each proposal flips one uniformly selected spin. Because the single-spin-flip proposal is symmetric, the proposed configuration $\{s\}'$ is accepted with the Metropolis probability,\cite{neuralnetwork,Gu2026}
\begin{equation}
    A(\{s\}\rightarrow\{s\}')
    =
    \min\!\left[
    1,
    \frac{|\psi_{\{\theta\}}(\{s\}')|^2}
    {|\psi_{\{\theta\}}(\{s\})|^2}
    \right].
\end{equation}
Each optimization iteration begins with $2000$ single-spin proposals for thermalization or rethermalization. Each chain then contributes $1000$ retained configurations, with $20$ single-spin proposals between successive samples, giving a total of $30000$ samples per iteration. Chain states are preserved between optimization iterations so that the sampling can continuously follow the changing Born distribution.

The optimizer uses the sampled configurations to evaluate the local energy,
\begin{equation}
    E_{\mathrm{loc}}(\{s\})
    =
    -J\sum_i s_i s_{i+1}
    -h\sum_i
    \frac{\psi_{\{\theta\}}(\{s\}^i)}
    {\psi_{\{\theta\}}(\{s\})},
\end{equation}
where $\{s\}^i$ denotes the configuration obtained by flipping the $i$th spin. The variational energy is estimated by averaging the real part of the local energy over all samples. With $O_a(\{s\})=\partial\log\psi_{\{\theta\}}(\{s\})/\partial\theta_a$, the energy gradient is estimated from
\begin{equation}
    g_a
    =
    2\operatorname{Re}
    \left\langle
    \Delta E_{\mathrm{loc}}(\{s\})\,
    \Delta O_a^*(\{s\})
    \right\rangle ,
\end{equation}
where $\Delta$ denotes subtraction of the sample mean. A minibatch of $5000$ samples is used to estimate the gradient and the stochastic reconfiguration metric. The update direction $\delta\{\theta\}$ is obtained by solving,\cite{PhysRevLett.80.4558,neuralnetwork}
\begin{equation}
    \left[
    \operatorname{Re}
    \left(
    \frac{1}{B}\widetilde O^\dagger\widetilde O
    \right)
    +\lambda I
    \right]\delta\{\theta\}
    =-g ,
\end{equation}
where $\widetilde O$ is the centered logarithmic-derivative matrix. The damping is $\lambda=\max(0.05\,\overline{S}_{\mathrm{diag}},10^{-12})$, and the linear equation is solved using matrix-free conjugate gradients with at most $100$ iterations and a relative-residual tolerance of $10^{-5}$. The parameters are updated according to
\begin{equation}
    \{\theta\}_{k+1}
    =
    \{\theta\}_k+\eta\,\delta\{\theta\}_k ,
    \qquad \eta=1.0,
\end{equation}
with the Euclidean norm of each update clipped at $0.5$. Each stage allows at most $500$ iterations, and early stopping is triggered after $30$ consecutive iterations without a significant energy improvement.

The parameterized quantum annealing strategy (hereafter referred to as \emph{the strategy}) adds an outer loop over the transverse field to this fixed-$h$ variational optimization, as highlighted by the red elements in Fig.~\ref{figstrategy}. The complete sampling and optimization procedure is repeated for
\begin{equation}
    h_\alpha=1.0,\,0.9,\,0.8,\,\ldots,\,0.1 ,
\end{equation}
according to Eq.~\eqref{annealingeq}. Each stage independently minimizes the energy at its current transverse field, while the optimized parameter set provides the initialization for the next stage:
\begin{equation}
    \{\theta\}_{\mathrm{initial}}(h_{\alpha+1})
    =
    \{\theta\}_{\mathrm{opt}}(h_\alpha).
\end{equation}
Only the first stage starts from randomly initialized network parameters and spin configurations. Subsequent stages inherit both the optimized parameters and the thermalized Markov-chain configurations. Thus, the distinguishing feature of the strategy is not a modification of the fixed-$h$ optimizer, but the coordinated continuation of the Hamiltonian, the neural-network wavefunction, and the sampling states across successive optimization stages.

\section{Results and Discussion}
The network parameters are optimized using the standard procedures described above, except for the parameterized decrease of the transverse field, which demonstrates the effect of the parameterized quantum annealing strategy. Under a strong transverse field, \(h = 1\), direct optimization starting from completely random initialization and without a preparatory assumption gives the optimized ground-state energy \(E_{\text{opt}, h=1} = -127.016\), which is \(0.99754\) times the exact ground-state energy \(-127.329\). Direct optimization is therefore successful under a strong transverse field. However, with the same algorithmic parameter settings, the optimized result under a weak transverse field, \(h = 0.1\), reaches only \(95.947/100.25 = 0.957\) of the exact ground-state energy.

\begin{figure}
    \centering
    \includegraphics[width=0.5\linewidth]{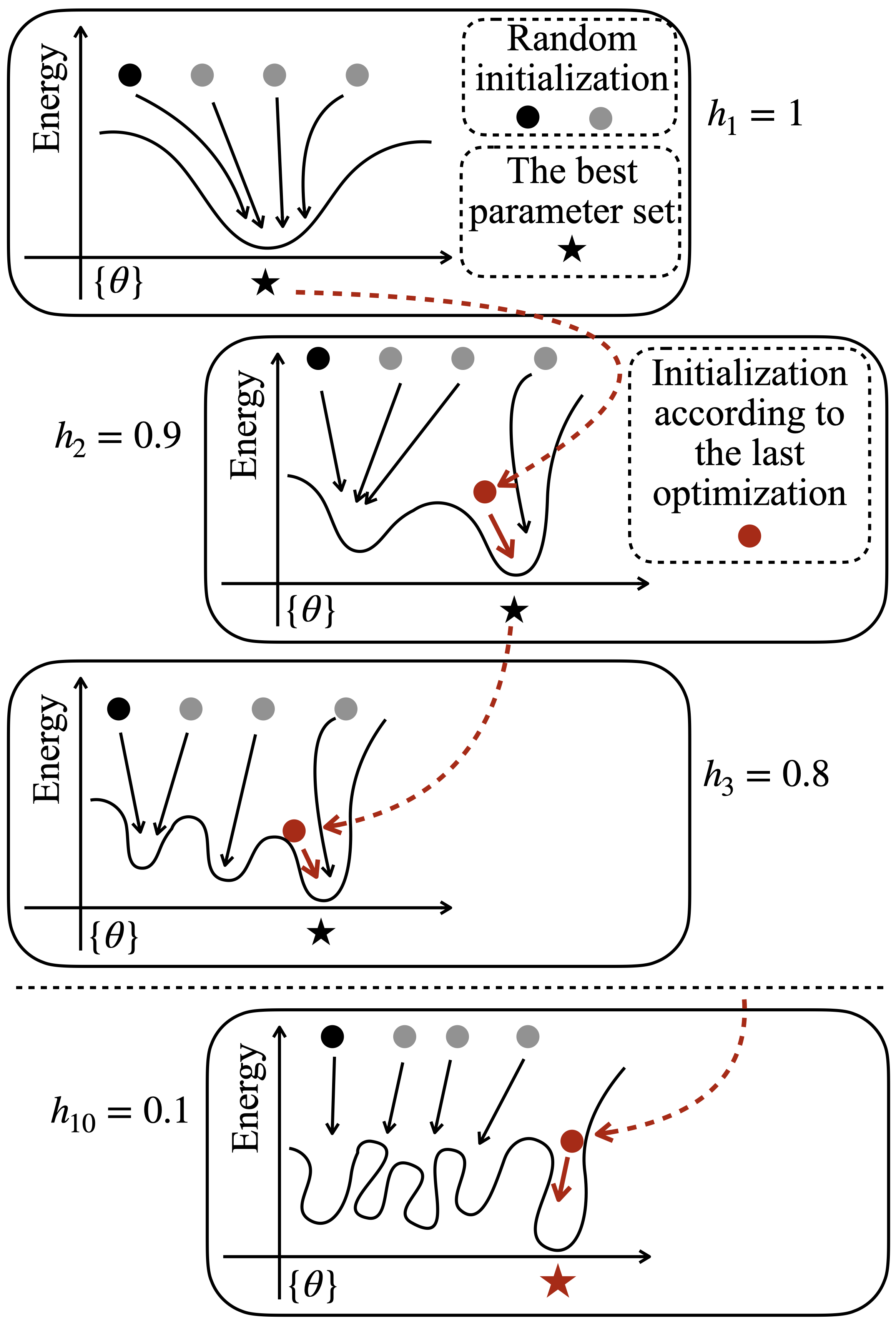}
    \caption{Schematic illustration of the parameterized quantum annealing strategy in the variational parameter space. Each panel shows a one-dimensional schematic projection of the energy landscape $E(\{\theta\};h_\alpha)$ for successive transverse fields $h_1=1.0$, $h_2=0.9$, $h_3=0.8$, and $h_{10}=0.1$. Black and gray dots denote possible starting points generated by random initialization, while the associated arrows illustrate possible optimization trajectories from these initial parameters. The stars mark the best parameter set $\{\theta\}_{\mathrm{opt}}(h_\alpha)$ obtained at each stage. Red dots indicate initializations inherited from the preceding optimized parameter set, and red dashed arrows represent the warm-start relation $\{\theta\}_{\mathrm{initial}}(h_{\alpha+1})=\{\theta\}_{\mathrm{opt}}(h_\alpha)$. The strategy guides the optimization toward a favorable basin as the transverse field decreases and the optimization landscape becomes increasingly complex. All energy curves and optimization trajectories are schematic and do not represent real-time quantum evolution.}
    \label{figcartoon}
\end{figure}

The success and failure of direct optimization under strong and weak transverse fields, respectively, can be interpreted schematically using the top and bottom panels of Fig.~\ref{figcartoon}. As mentioned previously, a strong transverse field tends to destroy the magnetic order of the classical ground states, and the wavefunction amplitudes are therefore distributed quite uniformly over the basis states of the Hilbert space. These approximately uniform wavefunction amplitudes are close to the randomly initialized neural network representation of the wavefunction to be optimized. Initialization with different random seeds does not affect the uniformity of the initial network wavefunction. Therefore, the optimization is likely to succeed regardless of the random initialization seed. The dots in the top panel of Fig.~\ref{figcartoon} denote different random initializations, and their optimization trajectories lead to the global minimum, which should correspond to the physical ground state according to the variational principle. Under a weak transverse field, by contrast, the ground-state wavefunction amplitudes concentrate around the classical ground-state configurations with ferromagnetic order. The randomly initialized network wavefunction with approximately uniform amplitudes is therefore far from the target ground state. Starting from random initialization, the optimization has a very high probability of becoming trapped in local minima instead of reaching the target global minimum, as illustrated in the bottom panel of Fig.~\ref{figcartoon}. Once the optimization becomes trapped in a local minimum, it fails to reach the target ground state.

The parameterized quantum annealing strategy requires repeated optimization with a decreasing transverse-field intensity, with the neural network parameters initialized from the optimized neural network of the preceding stage, except for the first initialization. This process is illustrated by the red arrows extending from the top to the bottom panels of Fig.~\ref{figcartoon}. In a nondegenerate gapped regime, the ground state varies smoothly with the transverse field. For a sufficiently small field increment $\Delta h$, the ground state at $h+\Delta h$ remains close to that at $h$,
\begin{equation}
    \lim_{\Delta h \to 0} |\psi_0 (h + \Delta h) - \psi_0 (h)| \to 0, \label{thesmallchange}
\end{equation}
thereby providing a favorable initialization close to the correct ground state for the subsequent variational optimization.

\begin{table}[htbp]
    \centering
    \caption{Comparison of ground-state energies for $N=100$ and $h=0.1$.}
    \label{tab:energy_comparison}
    \begin{tabular}{lccc}
        \hline
        & Direct optimization & The strategy & Exact ground state \\
        \hline
        Energy $E$ & $-95.947$ & $-100.248$ & $-100.250$ \\
        Energy ratio $E/E_0$ & $0.95708$ & $0.99998$ & $1$ \\
        $\mathrm{Var}(E_{\mathrm{loc}})$ & $2.06490$ & $0.0553$ & $0$\\
        \hline
    \end{tabular}
\end{table}

Tab.~\ref{tab:energy_comparison} summarizes the quality of direct optimization and optimization using the strategy under a weak transverse field. With the same network-parameter optimization algorithm settings, the optimized variational ground-state energy reaches \(0.99998\) of the exact ground-state energy. In addition, the variance of the sampled local energy, which serves as another measure of optimization quality, is reduced by approximately \(2\) orders of magnitude, which should be zero for exact ground state. The results in Tab.~\ref{tab:energy_comparison} have been tested using different random seeds and therefore provide strong evidence for the efficiency of the parameterized quantum annealing strategy.

\section{Outlooks}
As shown in Fig.~\ref{figstrategy}, the parameterized quantum annealing strategy enables highly precise optimization of a neural network many-body quantum state from random initialization without any preparatory knowledge of the target ground state. The theoretical support for the strategy has two requirements. The first is that the Hamiltonian to be optimized must contain both easy-to-optimize and hard-to-optimize terms, as in Eq.~\eqref{annealingeq}. This form enables a slow and smooth deformation of the optimization from the easy problem to the hard problem. The second requirement is that the ground state of the problem varies continuously with the parameter governing the hard-to-optimize term,
\begin{equation}
    \lim_{\Delta \beta \to 0} |\psi_0 (\beta + \Delta \beta) - \psi_0 (\beta)| \to 0,\label{conditionsmall}
\end{equation}
as in Eq.~\eqref{thesmallchange}. The application value of the strategy relies on the generality of these two requirements.

Classical physics usually gives an impression of certainty, whereas quantum physics gives an impression of uncertainty or randomness. If quantum phenomena dominate, the properties of the target problem should be easier to capture from a random initialization. Two examples are the quantum-fluctuation term of the transverse-field Ising model and the quantum-hopping term of the Hubbard model. It therefore seems that the easy-to-optimize term in Eq.~\eqref{annealingeq} can generally be chosen to describe quantum phenomena, while the hard term corresponds to classical part,
\begin{equation}
    H(t) = \alpha(t) H_{\text{classical}} + \beta(t) H_{\text{quantum}}.\label{annealingall}
\end{equation}
Eq.~\eqref{annealingall} provides a possible route to finding the best solution to a problem by optimizing a combined problem and slowly decreasing \(\beta/\alpha\).

In this work, we demonstrate the applicability of the strategy to variational Monte Carlo optimization of a neural network representation of a complex problem. Using the strategy, we show that a neural network quantum state can be optimized to the ground state of the weak transverse-field Ising model with high precision, a result that cannot be achieved using a traditional optimization strategy without prior knowledge of the target state. Given the generality of the conditions in Eqs.~\eqref{annealingall} and \eqref{conditionsmall}, together with the expressibility of neural network representations, the parameterized quantum annealing strategy has the potential to be developed into an approach for addressing a broad class of optimization problems.


\begin{thebibliography}{32}
\expandafter\ifx\csname natexlab\endcsname\relax\def\natexlab#1{#1}\fi
\expandafter\ifx\csname bibnamefont\endcsname\relax
  \def\bibnamefont#1{#1}\fi
\expandafter\ifx\csname bibfnamefont\endcsname\relax
  \def\bibfnamefont#1{#1}\fi
\expandafter\ifx\csname citenamefont\endcsname\relax
  \def\citenamefont#1{#1}\fi
\expandafter\ifx\csname url\endcsname\relax
  \def\url#1{\texttt{#1}}\fi
\expandafter\ifx\csname urlprefix\endcsname\relax\def\urlprefix{URL }\fi
\providecommand{\bibinfo}[2]{#2}
\providecommand{\eprint}[2][]{\url{#2}}

\bibitem[{\citenamefont{Carleo and Troyer}(2017)}]{neuralnetwork}
\bibinfo{author}{\bibfnamefont{G.}~\bibnamefont{Carleo}} \bibnamefont{and} \bibinfo{author}{\bibfnamefont{M.}~\bibnamefont{Troyer}}, \bibinfo{journal}{Science} \textbf{\bibinfo{volume}{355}}, \bibinfo{pages}{602} (\bibinfo{year}{2017}), \eprint{https://www.science.org/doi/pdf/10.1126/science.aag2302}, \urlprefix\url{https://www.science.org/doi/abs/10.1126/science.aag2302}.

\bibitem[{\citenamefont{Gu et~al.}(2026)\citenamefont{Gu, Li, Lin, Zhan, Li, Huang, He, Wu, Xiang, Qin et~al.}}]{Gu2026}
\bibinfo{author}{\bibfnamefont{Y.}~\bibnamefont{Gu}}, \bibinfo{author}{\bibfnamefont{W.}~\bibnamefont{Li}}, \bibinfo{author}{\bibfnamefont{H.}~\bibnamefont{Lin}}, \bibinfo{author}{\bibfnamefont{B.}~\bibnamefont{Zhan}}, \bibinfo{author}{\bibfnamefont{R.}~\bibnamefont{Li}}, \bibinfo{author}{\bibfnamefont{Y.}~\bibnamefont{Huang}}, \bibinfo{author}{\bibfnamefont{D.}~\bibnamefont{He}}, \bibinfo{author}{\bibfnamefont{Y.}~\bibnamefont{Wu}}, \bibinfo{author}{\bibfnamefont{T.}~\bibnamefont{Xiang}}, \bibinfo{author}{\bibfnamefont{M.}~\bibnamefont{Qin}}, \bibnamefont{et~al.}, \bibinfo{journal}{Nature Communications} \textbf{\bibinfo{volume}{17}}, \bibinfo{pages}{7838} (\bibinfo{year}{2026}), ISSN \bibinfo{issn}{2041-1723}, \urlprefix\url{https://doi.org/10.1038/s41467-026-74028-6}.

\bibitem[{\citenamefont{Lange et~al.}(2024)\citenamefont{Lange, Van~de Walle, Abedinnia, and Bohrdt}}]{Lange_2024}
\bibinfo{author}{\bibfnamefont{H.}~\bibnamefont{Lange}}, \bibinfo{author}{\bibfnamefont{A.}~\bibnamefont{Van~de Walle}}, \bibinfo{author}{\bibfnamefont{A.}~\bibnamefont{Abedinnia}}, \bibnamefont{and} \bibinfo{author}{\bibfnamefont{A.}~\bibnamefont{Bohrdt}}, \bibinfo{journal}{Quantum Science and Technology} \textbf{\bibinfo{volume}{9}}, \bibinfo{pages}{040501} (\bibinfo{year}{2024}), \urlprefix\url{https://doi.org/10.1088/2058-9565/ad7168}.

\bibitem[{\citenamefont{Cai and Liu}(2018)}]{PhysRevB.97.035116}
\bibinfo{author}{\bibfnamefont{Z.}~\bibnamefont{Cai}} \bibnamefont{and} \bibinfo{author}{\bibfnamefont{J.}~\bibnamefont{Liu}}, \bibinfo{journal}{Phys. Rev. B} \textbf{\bibinfo{volume}{97}}, \bibinfo{pages}{035116} (\bibinfo{year}{2018}), \urlprefix\url{https://link.aps.org/doi/10.1103/PhysRevB.97.035116}.

\bibitem[{\citenamefont{Choo et~al.}(2018)\citenamefont{Choo, Carleo, Regnault, and Neupert}}]{PhysRevLett.121.167204}
\bibinfo{author}{\bibfnamefont{K.}~\bibnamefont{Choo}}, \bibinfo{author}{\bibfnamefont{G.}~\bibnamefont{Carleo}}, \bibinfo{author}{\bibfnamefont{N.}~\bibnamefont{Regnault}}, \bibnamefont{and} \bibinfo{author}{\bibfnamefont{T.}~\bibnamefont{Neupert}}, \bibinfo{journal}{Phys. Rev. Lett.} \textbf{\bibinfo{volume}{121}}, \bibinfo{pages}{167204} (\bibinfo{year}{2018}), \urlprefix\url{https://link.aps.org/doi/10.1103/PhysRevLett.121.167204}.

\bibitem[{\citenamefont{Reh et~al.}(2023)\citenamefont{Reh, Schmitt, and G{\"a}rttner}}]{PhysRevB.107.195115}
\bibinfo{author}{\bibfnamefont{M.}~\bibnamefont{Reh}}, \bibinfo{author}{\bibfnamefont{M.}~\bibnamefont{Schmitt}}, \bibnamefont{and} \bibinfo{author}{\bibfnamefont{M.}~\bibnamefont{G{\"a}rttner}}, \bibinfo{journal}{Phys. Rev. B} \textbf{\bibinfo{volume}{107}}, \bibinfo{pages}{195115} (\bibinfo{year}{2023}), \urlprefix\url{https://link.aps.org/doi/10.1103/PhysRevB.107.195115}.

\bibitem[{\citenamefont{Schmitt and Heyl}(2020)}]{PhysRevLett.125.100503}
\bibinfo{author}{\bibfnamefont{M.}~\bibnamefont{Schmitt}} \bibnamefont{and} \bibinfo{author}{\bibfnamefont{M.}~\bibnamefont{Heyl}}, \bibinfo{journal}{Phys. Rev. Lett.} \textbf{\bibinfo{volume}{125}}, \bibinfo{pages}{100503} (\bibinfo{year}{2020}), \urlprefix\url{https://link.aps.org/doi/10.1103/PhysRevLett.125.100503}.

\bibitem[{\citenamefont{Mendes-Santos et~al.}(2023)\citenamefont{Mendes-Santos, Schmitt, and Heyl}}]{PhysRevLett.131.046501}
\bibinfo{author}{\bibfnamefont{T.}~\bibnamefont{Mendes-Santos}}, \bibinfo{author}{\bibfnamefont{M.}~\bibnamefont{Schmitt}}, \bibnamefont{and} \bibinfo{author}{\bibfnamefont{M.}~\bibnamefont{Heyl}}, \bibinfo{journal}{Phys. Rev. Lett.} \textbf{\bibinfo{volume}{131}}, \bibinfo{pages}{046501} (\bibinfo{year}{2023}), \urlprefix\url{https://link.aps.org/doi/10.1103/PhysRevLett.131.046501}.

\bibitem[{\citenamefont{Schmitt et~al.}(2022)\citenamefont{Schmitt, Rams, Dziarmaga, Heyl, and Zurek}}]{doi:10.1126/sciadv.abl6850}
\bibinfo{author}{\bibfnamefont{M.}~\bibnamefont{Schmitt}}, \bibinfo{author}{\bibfnamefont{M.~M.} \bibnamefont{Rams}}, \bibinfo{author}{\bibfnamefont{J.}~\bibnamefont{Dziarmaga}}, \bibinfo{author}{\bibfnamefont{M.}~\bibnamefont{Heyl}}, \bibnamefont{and} \bibinfo{author}{\bibfnamefont{W.~H.} \bibnamefont{Zurek}}, \bibinfo{journal}{Science Advances} \textbf{\bibinfo{volume}{8}}, \bibinfo{pages}{eabl6850} (\bibinfo{year}{2022}), \eprint{https://www.science.org/doi/pdf/10.1126/sciadv.abl6850}, \urlprefix\url{https://www.science.org/doi/abs/10.1126/sciadv.abl6850}.

\bibitem[{\citenamefont{Stinchcombe}(1973)}]{Stinchcombe_1973}
\bibinfo{author}{\bibfnamefont{R.~B.} \bibnamefont{Stinchcombe}}, \bibinfo{journal}{Journal of Physics C: Solid State Physics} \textbf{\bibinfo{volume}{6}}, \bibinfo{pages}{2459} (\bibinfo{year}{1973}), \urlprefix\url{https://doi.org/10.1088/0022-3719/6/15/009}.

\bibitem[{\citenamefont{Curro et~al.}(2024)\citenamefont{Curro, Danesh, and Singh}}]{PhysRevB.110.075112}
\bibinfo{author}{\bibfnamefont{N.}~\bibnamefont{Curro}}, \bibinfo{author}{\bibfnamefont{K.}~\bibnamefont{Danesh}}, \bibnamefont{and} \bibinfo{author}{\bibfnamefont{R.~R.~P.} \bibnamefont{Singh}}, \bibinfo{journal}{Phys. Rev. B} \textbf{\bibinfo{volume}{110}}, \bibinfo{pages}{075112} (\bibinfo{year}{2024}), \urlprefix\url{https://link.aps.org/doi/10.1103/PhysRevB.110.075112}.

\bibitem[{\citenamefont{Koziol et~al.}(2021)\citenamefont{Koziol, Langheld, Kapfer, and Schmidt}}]{PhysRevB.103.245135}
\bibinfo{author}{\bibfnamefont{J.~A.} \bibnamefont{Koziol}}, \bibinfo{author}{\bibfnamefont{A.}~\bibnamefont{Langheld}}, \bibinfo{author}{\bibfnamefont{S.~C.} \bibnamefont{Kapfer}}, \bibnamefont{and} \bibinfo{author}{\bibfnamefont{K.~P.} \bibnamefont{Schmidt}}, \bibinfo{journal}{Phys. Rev. B} \textbf{\bibinfo{volume}{103}}, \bibinfo{pages}{245135} (\bibinfo{year}{2021}), \urlprefix\url{https://link.aps.org/doi/10.1103/PhysRevB.103.245135}.

\bibitem[{\citenamefont{Mott and Peierls}(1937)}]{Mott_1937}
\bibinfo{author}{\bibfnamefont{N.~F.} \bibnamefont{Mott}} \bibnamefont{and} \bibinfo{author}{\bibfnamefont{R.}~\bibnamefont{Peierls}}, \bibinfo{journal}{Proceedings of the Physical Society} \textbf{\bibinfo{volume}{49}}, \bibinfo{pages}{72} (\bibinfo{year}{1937}), \urlprefix\url{https://doi.org/10.1088/0959-5309/49/4S/308}.

\bibitem[{\citenamefont{Mott}(1949)}]{Mott_1949}
\bibinfo{author}{\bibfnamefont{N.~F.} \bibnamefont{Mott}}, \bibinfo{journal}{Proceedings of the Physical Society. Section A} \textbf{\bibinfo{volume}{62}}, \bibinfo{pages}{416} (\bibinfo{year}{1949}), \urlprefix\url{https://doi.org/10.1088/0370-1298/62/7/303}.

\bibitem[{\citenamefont{MOTT}(1968)}]{RevModPhys.40.677}
\bibinfo{author}{\bibfnamefont{N.~F.} \bibnamefont{MOTT}}, \bibinfo{journal}{Rev. Mod. Phys.} \textbf{\bibinfo{volume}{40}}, \bibinfo{pages}{677} (\bibinfo{year}{1968}), \urlprefix\url{https://link.aps.org/doi/10.1103/RevModPhys.40.677}.

\bibitem[{\citenamefont{Anderson}(1959)}]{PhysRev.115.2}
\bibinfo{author}{\bibfnamefont{P.~W.} \bibnamefont{Anderson}}, \bibinfo{journal}{Phys. Rev.} \textbf{\bibinfo{volume}{115}}, \bibinfo{pages}{2} (\bibinfo{year}{1959}), \urlprefix\url{https://link.aps.org/doi/10.1103/PhysRev.115.2}.

\bibitem[{\citenamefont{LeBlanc et~al.}(2015)\citenamefont{LeBlanc, Antipov, Becca, Bulik, Chan, Chung, Deng, Ferrero, Henderson, Jim{\'e}nez-Hoyos et~al.}}]{PhysRevX.5.041041}
\bibinfo{author}{\bibfnamefont{J.~P.~F.} \bibnamefont{LeBlanc}}, \bibinfo{author}{\bibfnamefont{A.~E.} \bibnamefont{Antipov}}, \bibinfo{author}{\bibfnamefont{F.}~\bibnamefont{Becca}}, \bibinfo{author}{\bibfnamefont{I.~W.} \bibnamefont{Bulik}}, \bibinfo{author}{\bibfnamefont{G.~K.-L.} \bibnamefont{Chan}}, \bibinfo{author}{\bibfnamefont{C.-M.} \bibnamefont{Chung}}, \bibinfo{author}{\bibfnamefont{Y.}~\bibnamefont{Deng}}, \bibinfo{author}{\bibfnamefont{M.}~\bibnamefont{Ferrero}}, \bibinfo{author}{\bibfnamefont{T.~M.} \bibnamefont{Henderson}}, \bibinfo{author}{\bibfnamefont{C.~A.} \bibnamefont{Jim{\'e}nez-Hoyos}}, \bibnamefont{et~al.} (\bibinfo{collaboration}{Simons Collaboration on the Many-Electron Problem}), \bibinfo{journal}{Phys. Rev. X} \textbf{\bibinfo{volume}{5}}, \bibinfo{pages}{041041} (\bibinfo{year}{2015}), \urlprefix\url{https://link.aps.org/doi/10.1103/PhysRevX.5.041041}.

\bibitem[{\citenamefont{Hirsch and Tang}(1989)}]{PhysRevLett.62.591}
\bibinfo{author}{\bibfnamefont{J.~E.} \bibnamefont{Hirsch}} \bibnamefont{and} \bibinfo{author}{\bibfnamefont{S.}~\bibnamefont{Tang}}, \bibinfo{journal}{Phys. Rev. Lett.} \textbf{\bibinfo{volume}{62}}, \bibinfo{pages}{591} (\bibinfo{year}{1989}), \urlprefix\url{https://link.aps.org/doi/10.1103/PhysRevLett.62.591}.

\bibitem[{\citenamefont{Sherrington and Kirkpatrick}(2025)}]{Sherrington2025}
\bibinfo{author}{\bibfnamefont{D.}~\bibnamefont{Sherrington}} \bibnamefont{and} \bibinfo{author}{\bibfnamefont{S.}~\bibnamefont{Kirkpatrick}}, \bibinfo{journal}{Nature Reviews Physics} \textbf{\bibinfo{volume}{7}}, \bibinfo{pages}{528} (\bibinfo{year}{2025}), ISSN \bibinfo{issn}{2522-5820}, \urlprefix\url{https://doi.org/10.1038/s42254-025-00871-z}.

\bibitem[{\citenamefont{Parisi}(2006)}]{Parisispinglass}
\bibinfo{author}{\bibfnamefont{G.}~\bibnamefont{Parisi}}, \bibinfo{journal}{Proceedings of the National Academy of Sciences} \textbf{\bibinfo{volume}{103}}, \bibinfo{pages}{7948} (\bibinfo{year}{2006}), \eprint{https://www.pnas.org/doi/pdf/10.1073/pnas.0601120103}, \urlprefix\url{https://www.pnas.org/doi/abs/10.1073/pnas.0601120103}.

\bibitem[{\citenamefont{Wannier}(1950)}]{PhysRev.79.357}
\bibinfo{author}{\bibfnamefont{G.~H.} \bibnamefont{Wannier}}, \bibinfo{journal}{Phys. Rev.} \textbf{\bibinfo{volume}{79}}, \bibinfo{pages}{357} (\bibinfo{year}{1950}), \urlprefix\url{https://link.aps.org/doi/10.1103/PhysRev.79.357}.

\bibitem[{\citenamefont{Wannier}(1973)}]{PhysRevB.7.5017}
\bibinfo{author}{\bibfnamefont{G.~H.} \bibnamefont{Wannier}}, \bibinfo{journal}{Phys. Rev. B} \textbf{\bibinfo{volume}{7}}, \bibinfo{pages}{5017} (\bibinfo{year}{1973}), \urlprefix\url{https://link.aps.org/doi/10.1103/PhysRevB.7.5017}.

\bibitem[{\citenamefont{King et~al.}(2025)\citenamefont{King, Nocera, Rams, Dziarmaga, Wiersema, Bernoudy, Raymond, Kaushal, Heinsdorf, Harris et~al.}}]{scienceannealing}
\bibinfo{author}{\bibfnamefont{A.~D.} \bibnamefont{King}}, \bibinfo{author}{\bibfnamefont{A.}~\bibnamefont{Nocera}}, \bibinfo{author}{\bibfnamefont{M.~M.} \bibnamefont{Rams}}, \bibinfo{author}{\bibfnamefont{J.}~\bibnamefont{Dziarmaga}}, \bibinfo{author}{\bibfnamefont{R.}~\bibnamefont{Wiersema}}, \bibinfo{author}{\bibfnamefont{W.}~\bibnamefont{Bernoudy}}, \bibinfo{author}{\bibfnamefont{J.}~\bibnamefont{Raymond}}, \bibinfo{author}{\bibfnamefont{N.}~\bibnamefont{Kaushal}}, \bibinfo{author}{\bibfnamefont{N.}~\bibnamefont{Heinsdorf}}, \bibinfo{author}{\bibfnamefont{R.}~\bibnamefont{Harris}}, \bibnamefont{et~al.}, \bibinfo{journal}{Science} \textbf{\bibinfo{volume}{388}}, \bibinfo{pages}{199} (\bibinfo{year}{2025}), \urlprefix\url{https://www.science.org/doi/abs/10.1126/science.ado6285}.

\bibitem[{\citenamefont{Leone et~al.}(2026)\citenamefont{Leone, Dutta, Heyl, Prati, and Torta}}]{leone2026solvingclassicalquantumspin}
\bibinfo{author}{\bibfnamefont{L.}~\bibnamefont{Leone}}, \bibinfo{author}{\bibfnamefont{A.}~\bibnamefont{Dutta}}, \bibinfo{author}{\bibfnamefont{M.}~\bibnamefont{Heyl}}, \bibinfo{author}{\bibfnamefont{E.}~\bibnamefont{Prati}}, \bibnamefont{and} \bibinfo{author}{\bibfnamefont{P.}~\bibnamefont{Torta}}, \emph{\bibinfo{title}{Solving classical and quantum spin glasses with deep boltzmann quantum states}} (\bibinfo{year}{2026}), \eprint{2605.15899}, \urlprefix\url{https://arxiv.org/abs/2605.15899}.

\bibitem[{\citenamefont{Inack et~al.}(2022)\citenamefont{Inack, Morawetz, and Melko}}]{condmat7020038}
\bibinfo{author}{\bibfnamefont{E.~M.} \bibnamefont{Inack}}, \bibinfo{author}{\bibfnamefont{S.}~\bibnamefont{Morawetz}}, \bibnamefont{and} \bibinfo{author}{\bibfnamefont{R.~G.} \bibnamefont{Melko}}, \bibinfo{journal}{Condensed Matter} \textbf{\bibinfo{volume}{7}} (\bibinfo{year}{2022}), ISSN \bibinfo{issn}{2410-3896}, \urlprefix\url{https://www.mdpi.com/2410-3896/7/2/38}.

\bibitem[{\citenamefont{Machaczek et~al.}(2025)\citenamefont{Machaczek, Pollet, and Liu}}]{SciPostPhys.18.3.112}
\bibinfo{author}{\bibfnamefont{M.}~\bibnamefont{Machaczek}}, \bibinfo{author}{\bibfnamefont{L.}~\bibnamefont{Pollet}}, \bibnamefont{and} \bibinfo{author}{\bibfnamefont{K.}~\bibnamefont{Liu}}, \bibinfo{journal}{SciPost Phys.} \textbf{\bibinfo{volume}{18}}, \bibinfo{pages}{112} (\bibinfo{year}{2025}), \urlprefix\url{https://scipost.org/10.21468/SciPostPhys.18.3.112}.

\bibitem[{\citenamefont{Rajak et~al.}(2022)\citenamefont{Rajak, Suzuki, Dutta, and Chakrabarti}}]{10.1098/rsta.2021.0417}
\bibinfo{author}{\bibfnamefont{A.}~\bibnamefont{Rajak}}, \bibinfo{author}{\bibfnamefont{S.}~\bibnamefont{Suzuki}}, \bibinfo{author}{\bibfnamefont{A.}~\bibnamefont{Dutta}}, \bibnamefont{and} \bibinfo{author}{\bibfnamefont{B.~K.} \bibnamefont{Chakrabarti}}, \bibinfo{journal}{Philosophical Transactions of the Royal Society A: Mathematical, Physical and Engineering Sciences} \textbf{\bibinfo{volume}{381}}, \bibinfo{pages}{20210417} (\bibinfo{year}{2022}), ISSN \bibinfo{issn}{1364-503X}, \urlprefix\url{https://doi.org/10.1098/rsta.2021.0417}.

\bibitem[{\citenamefont{Quinton et~al.}(2025)\citenamefont{Quinton, Myhr, Barani, Crespo~del Granado, and Zhang}}]{Quinton2025}
\bibinfo{author}{\bibfnamefont{F.~A.} \bibnamefont{Quinton}}, \bibinfo{author}{\bibfnamefont{P.~A.~S.} \bibnamefont{Myhr}}, \bibinfo{author}{\bibfnamefont{M.}~\bibnamefont{Barani}}, \bibinfo{author}{\bibfnamefont{P.}~\bibnamefont{Crespo~del Granado}}, \bibnamefont{and} \bibinfo{author}{\bibfnamefont{H.}~\bibnamefont{Zhang}}, \bibinfo{journal}{Scientific Reports} \textbf{\bibinfo{volume}{15}}, \bibinfo{pages}{12733} (\bibinfo{year}{2025}), ISSN \bibinfo{issn}{2045-2322}, \urlprefix\url{https://doi.org/10.1038/s41598-025-96220-2}.

\bibitem[{\citenamefont{Slater and Koster}(1954)}]{PhysRev.94.1498}
\bibinfo{author}{\bibfnamefont{J.~C.} \bibnamefont{Slater}} \bibnamefont{and} \bibinfo{author}{\bibfnamefont{G.~F.} \bibnamefont{Koster}}, \bibinfo{journal}{Phys. Rev.} \textbf{\bibinfo{volume}{94}}, \bibinfo{pages}{1498} (\bibinfo{year}{1954}), \urlprefix\url{https://link.aps.org/doi/10.1103/PhysRev.94.1498}.

\bibitem[{\citenamefont{Lieb et~al.}(1961)\citenamefont{Lieb, Schultz, and Mattis}}]{LIEB1961407}
\bibinfo{author}{\bibfnamefont{E.}~\bibnamefont{Lieb}}, \bibinfo{author}{\bibfnamefont{T.}~\bibnamefont{Schultz}}, \bibnamefont{and} \bibinfo{author}{\bibfnamefont{D.}~\bibnamefont{Mattis}}, \bibinfo{journal}{Annals of Physics} \textbf{\bibinfo{volume}{16}}, \bibinfo{pages}{407} (\bibinfo{year}{1961}), ISSN \bibinfo{issn}{0003-4916}, \urlprefix\url{https://www.sciencedirect.com/science/article/pii/0003491661901154}.

\bibitem[{\citenamefont{Pfeuty}(1970)}]{PFEUTY197079}
\bibinfo{author}{\bibfnamefont{P.}~\bibnamefont{Pfeuty}}, \bibinfo{journal}{Annals of Physics} \textbf{\bibinfo{volume}{57}}, \bibinfo{pages}{79} (\bibinfo{year}{1970}), ISSN \bibinfo{issn}{0003-4916}, \urlprefix\url{https://www.sciencedirect.com/science/article/pii/0003491670902708}.

\bibitem[{\citenamefont{Sorella}(1998)}]{PhysRevLett.80.4558}
\bibinfo{author}{\bibfnamefont{S.}~\bibnamefont{Sorella}}, \bibinfo{journal}{Phys. Rev. Lett.} \textbf{\bibinfo{volume}{80}}, \bibinfo{pages}{4558} (\bibinfo{year}{1998}), \urlprefix\url{https://link.aps.org/doi/10.1103/PhysRevLett.80.4558}.

\end{thebibliography}

\end{document}